\documentclass[10pt,conference]{IEEEtran}
\IEEEoverridecommandlockouts

\usepackage{cite}
\usepackage{amsmath,amssymb,amsfonts}
\usepackage{mathtools}
\IfFileExists{stmaryrd.sty}{%
  \usepackage{stmaryrd}
}{%
  \newcommand{\llbracket}{\mathopen{[\![}}
  \newcommand{\rrbracket}{\mathclose{]\!]}}
}
\usepackage{graphicx}
\usepackage{textcomp}
\usepackage{xcolor}
\usepackage{colortbl}
\usepackage{comment}
\usepackage{booktabs}
\usepackage{multirow}
\usepackage{multicol}
\usepackage{array}
\usepackage{makecell}
\usepackage{placeins}
\usepackage{enumitem}
\usepackage{tikz}
\usepackage{listings}
\usepackage{xurl}
\usepackage{eso-pic}
\usepackage{latexml}
\newcommand{\arxivnotice}{Accepted at the IEEE/ACM International Conference on Software Engineering (ICSE 2027).
\copyright~2027 IEEE. Personal use of this material is permitted.
Permission from IEEE must be obtained for all other uses, in any current or future media,
including reprinting/republishing this material for advertising or promotional purposes,
creating new collective works, for resale or redistribution to servers or lists,
or reuse of any copyrighted component of this work in other works.}
\usepackage[most]{tcolorbox}
\tcbset{rqanswer/.style={colback=white,colframe=black!30,boxrule=0.4pt,left=1pt,right=1pt,top=0pt,bottom=0pt}}
\newtcolorbox{rqanswer1}{rqanswer,title={Answer to RQ1}}
\newtcolorbox{rqanswer2}{rqanswer,title={Answer to RQ2}}
\newtcolorbox{rqanswer3}{rqanswer,title={Answer to RQ3}}
\newtcolorbox{rqanswer4}{rqanswer,title={Answer to RQ4}}

\IfFileExists{algorithm2e.sty}{%
  \usepackage[linesnumbered, ruled, vlined]{algorithm2e}
  \SetAlgoNlRelativeSize{-1}
  \SetNlSty{textbf}{}{:}
  \SetKwInput{KwInput}{Input}
  \SetKwInput{KwOutput}{Output}
  \SetAlgoSkip{1pt}
}{}

\newsavebox{\fitcolumnbox}
\newcommand{\fitcolumn}[1]{\sbox{\fitcolumnbox}{#1}\ifdim\wd\fitcolumnbox>\columnwidth\resizebox{\columnwidth}{!}{\usebox{\fitcolumnbox}}\else\usebox{\fitcolumnbox}\fi}
\newtheorem{definition}{Definition}
\def\BibTeX{{\rm B\kern-.05em{\sc i\kern-.025em b}\kern-.08em
    T\kern-.1667em\lower.7ex\hbox{E}\kern-.125emX}}

\begin{document}
\iflatexml\else
\AddToShipoutPictureBG*{\AtPageUpperLeft{\put(\LenToUnit{0.5\paperwidth},\LenToUnit{-5mm}){\makebox(0,0)[t]{\parbox{\textwidth}{\fontsize{7}{8}\selectfont\arxivnotice}}}}}
\fi

\title{Operational Environment Boundary Testing for Infrastructure as Code}

\author{
\IEEEauthorblockN{Junhee Lee\IEEEauthorrefmark{1}\IEEEauthorrefmark{2},
Yong-Jun Shin\IEEEauthorrefmark{1},
Sungjoo Kang\IEEEauthorrefmark{1},
In-Young Ko\IEEEauthorrefmark{2}}
\IEEEauthorblockA{\IEEEauthorrefmark{1}Physical Artificial Intelligence Research Laboratory, ETRI, Daejeon, Republic of Korea}
\IEEEauthorblockA{\IEEEauthorrefmark{2}School of Computing, KAIST, Daejeon, Republic of Korea}
\IEEEauthorblockA{\{j.h.lee, yjshin, sjkang\}@etri.re.kr, \{the78910, iko\}@kaist.ac.kr}
}

\maketitle

\iflatexml
\noindent\arxivnotice\par
\fi

\begin{abstract}
Infrastructure as Code (IaC) automates deployment, but every artifact relies on assumptions about the target platform, network, and existing system state.
Reused in another environment, an artifact may succeed in one place and fail in another, and such failures can emerge at run time.
Because the environment space is large and each deployment test can be costly, exhaustive testing is impractical. Coverage and static-analysis results alone do not establish an executed passing/failing pair that narrows triage to a single changed environment field.
To avoid exhausting that space, we formulate finding these pairs as a budgeted search over a tester-chosen set of environments.
We call a passing/failing pair that differs in exactly one represented environment field an Operational Environment Boundary (OEB). For triage, an OEB records the changed field and its value in the failing environment.
We define OEB testing as this search problem and build a container-based framework for provisioning each environment, executing the playbook, checking completion, and detecting OEBs. The compared search methods share the executor and OEB detector. We design EnvScout to expand from passing configurations toward single-field neighbors for early OEB discovery.
On 13 public Ansible playbooks, we measured executions to the first OEB, capping each run's count at 100. EnvScout needed fewer executions on average than each of the five search baselines and, in a separate comparison, fewer than an adaptation of Skoll's adaptive configuration search, with sequential executions within each run. The first 300 cases in unprioritized combinatorial suites contained at most one adjacent pair. With adjacent pairs first, the recorded outcomes of the first 300 cases yielded OEBs on 4 of 13 playbooks.
A discovered OEB can be used to check for the observed failing condition before deployment.\looseness=-1
\end{abstract}

\begin{IEEEkeywords}
Infrastructure as Code, IaC Testing, Operational Environment Boundary Testing, Ansible
\end{IEEEkeywords}

\section{Introduction}\label{sec:intro}

Infrastructure as Code (IaC) manages computing infrastructure through machine-readable definition files~\cite{morris2016infrastructure}. These files let organizations apply software engineering practices such as version control, automated testing, and reuse to infrastructure~\cite{guerriero2019adoption,spinellis2012don,hummer2013testing}.

This reuse, however, separates the context where an artifact is authored from the contexts where it is later deployed.
IaC artifacts can assume a particular operating system or the presence of a package without checking either condition~\cite{sobhani2025works}.
In operation, configuration differences between development and production persist~\cite{carvalho2025mitigating}, and prior IaC studies report recurring state- and environment-dependent failures~\cite{drosos2024oopsla,hassan2024fse,sotiropoulos2020icse}.
IaC specifies the desired infrastructure state. The host operating system (OS), network policy, and existing system state remain outside the tool's control and vary across deployment targets.
When an artifact's assumptions no longer hold in production, differences in platform, network, or residual system state may determine whether it succeeds or fails. We call this an \emph{environment-sensitive fault}~\cite{drosos2024oopsla}.

A single failed execution is hard for a developer to act on, because its log may equally indicate a playbook bug, an unsupported platform, a missing dependency, a transient network condition, or leftover state on the target.
When the same artifact passes in one environment and fails in another that differs in a single field, this \emph{contrast} gives the developer a concrete field to inspect, guard, patch, or document.
Three practical obstacles make such contrasts hard to produce.
First, prior environment-testing work prioritizes tests across a fixed pool of known environments~\cite{kwon2018icse,khalid2014fse}, and Skoll's adaptive search~\cite{memon2004icse} probes neighbors of failing configurations. Neither approach synthesizes environments to find replayable deployment contrasts between adjacent configurations.
Second, unlike stateless application code, testing IaC requires an isolated environment per test and incurs substantial end-to-end (E2E) execution cost~\cite{hummer2013testing}.
Third, environments must be synthesized on demand, and inter-field \emph{static constraints} make many combinations infeasible (e.g., our schema requires \texttt{apt} for Ubuntu).
With each evaluation costing minutes of provisioning, exhaustive exploration is impractical.
\global\looseness=-1
Practitioners identify testability as a major IaC challenge~\cite{guerriero2019adoption}.

To address these challenges, we formulate environment testing as a search over a structured operational-environment space and define the evidence object developers need.
A tester-authored schema defines this space. We chose its three dimensions (Platform $\Phi$, Network $\mathcal{N}$, and Initial State $\mathcal{I}$) to represent recurring environment-sensitive fault conditions reported in prior work. The framework synthesizes environments from the schema and runs the IaC artifact in them.
Within this space, an \emph{Operational Environment Boundary} (OEB) is a pair of tested environments that differ in a single schema field, which can bundle several raw values, where one passes and the other does not.
Such a pair offers replayable evidence for triage.
\emph{EnvScout}, our search policy, expands from known-passing configurations along single-field neighbors and uses outcomes to guide later proposals under a fixed budget. Passing configurations serve as seeds. Failures trigger probes toward a nearby pass (bridges) or repairs, and stretches without a new OEB trigger stall recovery.

We evaluate the framework and policies on 13 public Ansible playbooks.
The first research question (RQ1) examines which boundaries appear, at what stage their non-passing configurations fail, and how consistently three human annotators and the stage classifier label the failure stage.
RQ2 measures how early EnvScout finds the first boundary under budget, RQ3 checks whether high $t$-way combinatorial coverage coincides with boundary evidence, and RQ4 compares EnvScout against adapted Skoll, base choice, and discover-then-minimize. We use examples to test whether selected boundaries can become explicit preflight checks.

The contributions of this work are as follows.
\begin{itemize}[leftmargin=*,itemsep=2pt]
\item \textbf{Problem and evidence formulation.}
A search formulation of IaC environment testing centered on the OEB, a single-field \textsc{Pass}/\textsc{Non-pass} contrast for triage, distinguished from delta debugging, adaptive configuration testing, and combinatorial coverage (Sections~\ref{sec:problem},~\ref{sec:relwork}).
\item \textbf{Framework for IaC environment testing.}
A container-based framework for synthesizing environments from the schema and running the IaC artifact in them, with the same OEB detector and stage classifier for every policy (Section~\ref{sec:framework}).
\item \textbf{EnvScout search policy.}
A task-specific policy for a sparse, expensive-to-execute space, expanding passing configurations into single-field neighbors and turning failures and OEB-free windows into new targeted proposals (Sections~\ref{sec:search},~\ref{sec:evaluation}).
\item \textbf{Empirical evaluation.}
An evaluation on 13 Ansible playbooks against search, adaptive, combinatorial-coverage, and minimization comparators, with a human-agreement check of the stage classifier, preflight-check examples, and a portability check on Puppet (Section~\ref{sec:evaluation}).
\end{itemize}

\section{Motivating Example}\label{sec:background}

\begin{figure}[!htbp]
  \centering
  \includegraphics[width=\columnwidth]{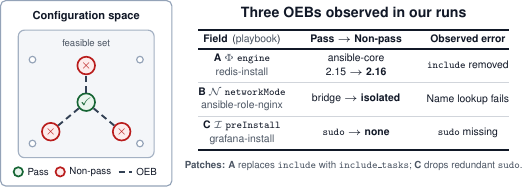}
  \caption{OEB testing. \emph{Left:} hollow circles mark untested configurations. Dashed edges join passing ($\checkmark$) and failing ($\times$) configurations differing in one field. \emph{Right:} three OEBs from our runs, one per dimension.}
  \label{fig:motivation}
\end{figure}

Fig.~\ref{fig:motivation} illustrates OEB testing in our containerized Ansible setting, pairing the configuration space (left) with three boundaries observed in our runs (right).
Each playbook passes in one environment but fails when a single schema field changes.
In~(A), \texttt{redis-install} passes with \texttt{engine} = ansible-core~2.15 ($\Phi$) but fails with~2.16, which removed the bare \texttt{include} directive.
In~(B), \texttt{ansible-role-nginx} passes with \texttt{networkMode} = \texttt{bridge} ($\mathcal{N}$) but fails with \texttt{isolated}, where the Domain Name System (DNS) lookup for the package mirror fails.
In~(C), \texttt{grafana-install} passes with \texttt{preInstall} = \texttt{sudo} ($\mathcal{I}$) but fails with \texttt{none}, where \texttt{sudo} is absent, because a task calls \texttt{sudo} in a play already running as root.
These three dimensions ($\Phi$, $\mathcal{N}$, and $\mathcal{I}$) span our environment schema (Section~\ref{sec:problem}) and capture recurring operational fault conditions documented in prior IaC work~\cite{drosos2024oopsla,hassan2024fse,sotiropoulos2020icse}.
A tool like Ansible abstracts \emph{how} a step runs, but not the engine version executing it or the target host's network policy and pre-existing state. The last two properties reside on the deployment target, so an author can observe their effects only by testing in those environments.
Each pair names the relevant field: replacing \texttt{include} with \texttt{include\_tasks} fixes~(A), and dropping the redundant \texttt{sudo} removes the \texttt{sudo} failure in~(C).
Section~\ref{sec:proposed_algorithm} traces how EnvScout finds~(B) step by step, and Section~\ref{sec:diagnostic-case} turns an occupied-port OEB into a preflight check.

In general, a single failed execution shows that a deployment broke without indicating which field matters.
An adjacent pass/non-pass pair records the outcome contrast for one field change.
Simply testing more environments or covering more value combinations cannot guarantee such evidence because the paired configurations must be adjacent.

Reaching these adjacent pairs within a practical budget is difficult.
In a constrained combinatorial space with many invalid configurations~\cite{cohen2008constructing}, random samples filtered by static constraints may still miss adjacent pass/non-pass pairs within budget, and every test is costly because fresh-environment provisioning and E2E playbook execution take minutes.
Static checks~\cite{shambaugh2016rehearsal} and execution-based tests of idempotence and convergence~\cite{hanappi2016oopsla,hummer2013testing} do not target adjacent pass/non-pass pairs across environments.

\section{Problem Definition}\label{sec:problem}

To define the problem precisely, we distinguish a \emph{concrete environment}, an executable deployment context, from the \emph{configuration} from which it is instantiated. A configuration assigns one value to each field of a tester-authored \emph{environment schema}.
Adjacency is defined over schema fields before execution, whereas \textsc{Pass} and \textsc{Non-pass} outcomes are observed only after execution.

An IaC artifact is deployed into an operational environment whose OS distribution, package sources, language runtimes, network policy, and pre-existing services or ports can all change whether it succeeds.
A tester picks which fields to vary, with an enumerated value set for each (an environment schema), and searches the resulting configuration space.
The tester need not predict failures: we draw the fields from fault conditions reported in prior IaC work (below), and a tester can add any field realizable in the framework.

\begin{definition}[Operational-environment schema and space]
\label{def:schema}
\normalfont
An operational-environment schema $\sigma$ is a tester-authored set of environment fields, each with an enumerated set of values.
In this paper, the fields are grouped into three dimensions, $\sigma=\langle \Phi,\mathcal{N},\mathcal{I}\rangle$: platform ($\Phi$), network ($\mathcal{N}$), and initial system state ($\mathcal{I}$).
The operational-environment space is the Cartesian product of these value sets,
\begin{equation}
  \Theta_\sigma = \Phi \times \mathcal{N} \times \mathcal{I},
\end{equation}
which is the set of all configurations $\theta$ representable under $\sigma$.
A single failure may involve fields from several dimensions.
\end{definition}

We choose these three dimensions as conservative testing axes motivated by prior IaC and infrastructure-configuration work, covering platform and OS/dependency compatibility for $\Phi$~\cite{drosos2024oopsla,sobhani2025works}, external-command/connectivity and network-configuration conditions for $\mathcal{N}$~\cite{drosos2024oopsla,bufalino2023kubesonde,fogel2015batfish,kakarla2020selfstarter}, and state-reconciliation, idempotence, and convergence concerns for $\mathcal{I}$~\cite{hassan2024fse,sotiropoulos2020icse,hummer2013testing,hanappi2016oopsla,shambaugh2016rehearsal}.

\begin{definition}[Feasible set]
\label{def:feasible}
\normalfont
The static constraint function $C_\sigma$ encodes compatibility rules that exclude configurations judged statically infeasible, such as an operating-system version incompatible with a required language runtime.
A configuration is feasible when it satisfies $C_\sigma$, yielding the feasible set
\begin{equation}
  \llbracket \sigma \rrbracket =
  \{ \theta \in \Theta_\sigma \mid C_\sigma(\theta)=\textsc{True} \}.
\end{equation}
All configurations discussed below are drawn from $\llbracket \sigma \rrbracket$.
\end{definition}

\begin{definition}[Outcome rule]
\label{def:outcome-rule}
\normalfont
For a feasible configuration $\theta$, the corresponding concrete environment is instantiated and E2E execution of an IaC artifact $\mathcal{P}$ is attempted.
The outcome rule maps the history of a valid execution to $Y_{\mathcal{P}}(\theta)\in\{\textsc{Pass},\textsc{Non-pass}\}$.
In our evaluated instantiation, \textsc{Pass} denotes executor-level deployment completion in which the target environment is instantiated, $\mathcal{P}$ completes without failed or unreachable tasks before the timeout, and the log shows a task banner (a \texttt{TASK} or \texttt{RUNNING HANDLER} line) and one successful \texttt{PLAY RECAP}.
\textsc{Non-pass} includes execution failures, timeouts, setup/instantiation failures of the tested environment, and unresolved failures; we also record each non-pass's \textit{failure stage} (Definition~\ref{def:signature}).
An evaluation ending with a test-bed failure outside the candidate (such as a container-daemon, registry, or disk error) is \textsc{Invalid}: it receives no outcome and never forms an OEB. Under in-place retries, it instead receives a test-bed tag and consumes the execution (Section~\ref{sec:framework}).
These labels record execution status only. Service correctness requires separate checks.
\end{definition}

\begin{definition}[Schema-relative adjacency]
\label{def:adjacency}
\normalfont
Let $\mathcal{U}_\sigma$ be the schema fields of $\sigma$ compared by the OEB detector, where each field may bundle multiple raw values (such as the set of occupied ports) into a single unit.
The schema-relative distance between feasible configurations is
\begin{equation}
  \mathrm{dist}_\sigma(\theta_1,\theta_2) =
  |\{u \in \mathcal{U}_\sigma \mid \theta_1[u] \neq \theta_2[u]\}|.
\end{equation}
Two configurations are adjacent when $\mathrm{dist}_\sigma(\theta_1,\theta_2)=1$.
Set-like list fields ignore order and duplicates, and any set difference counts as one schema-field difference.
Because a single field can bundle several raw entries, $\mathrm{dist}_\sigma=1$ means disagreement on one schema field even if multiple raw entries changed.
Bundling is a modeling choice of the tester: occupied ports, for example, form one list-valued field.
\end{definition}

\noindent\textbf{OEBs and interactions.}
An OEB alters one field, yet the underlying failure may still depend on several conditions.
When a failure requires both $x{=}1$ and $y{=}1$, the pair $(0,1)$ \textsc{Pass} and $(1,1)$ \textsc{Non-pass} forms an OEB on $x$: varying $x$ with $y{=}1$ exposes $x$, while $y$ remains implicit in the context.
OEB testing needs no shared baseline and, unlike interaction inference~\cite{yilmaz2006covering,nguyen2016fse}, does not infer interactions.

\begin{definition}[Operational Environment Boundary]
\label{def:oeb}
\normalfont
For an evaluated set $S \subseteq \llbracket \sigma \rrbracket$, an OEB is an evaluated adjacent pair with differing outcomes,
\begin{equation}
\begin{split}
  \mathcal{B}_S = \{(\theta_p,\theta_f) \mid
  &\theta_p,\theta_f \in S,\ \mathrm{dist}_\sigma(\theta_p,\theta_f)=1,\\
  &\hspace{-0.8em}Y_{\mathcal{P}}(\theta_p)=\textsc{Pass},\
   Y_{\mathcal{P}}(\theta_f)=\textsc{Non-pass}\}.
\end{split}
\end{equation}
The notation orients each pair so that $\theta_p$ is the passing configuration and $\theta_f$ is the non-passing configuration, while detection itself is symmetric in execution order.
An OEB provides paired evidence for triage. Identifying a root cause from this evidence requires replay and follow-up analysis.
\end{definition}

\begin{definition}[Boundary signature and stage view]
\label{def:signature}
\normalfont
An OEB is summarized by a boundary signature $(u,v,e)$ comprising the changed schema field $u$, its value $v=\theta_f[u]$ on the non-passing configuration, and a normalized error signature $e$.
Error messages vary widely, so normalization maps each non-passing log into an error class (for instance, ``Failed to start service: nginx'' becomes \texttt{SERVICE\_START\_FAILED}, while the recorded error label retains the object nginx), ensuring that failures of one class share one error signature.
For each non-pass we also record its \emph{failure stage} as environment setup/instantiation, IaC execution, a conservatively excluded IaC failure, a timeout or resource limit, or unresolved.
An \emph{outcome OEB} is any evaluated adjacent pair in $\mathcal{B}_S$ (Definition~\ref{def:oeb}) with differing \textsc{Pass} and \textsc{Non-pass} outcomes.
Deployment-failure OEBs (DF-OEBs) are the outcome OEBs whose non-passing side is classified as failing during IaC execution (a deployment failure, DF).
Reported measures exclude pairs whose non-passing side is a final timeout or that differ only in an unrealized network value (Section~\ref{sec:evaluation}).
\end{definition}

\newtheorem{problem}{Problem}
\begin{problem}[Budgeted OEB discovery]
\label{def:budgeted-objective}
\normalfont
\begin{equation}
\operatorname{maximize}\quad
\frac{1}{\Gamma}\sum_{t=1}^{\Gamma}\left|\mathcal{B}_{S_t}\right|.
\end{equation}
Within a budget of $\Gamma$ attempted configuration executions, the search selects feasible configurations.
$S_t$ contains configurations with observed outcomes among the first $t$ executions in recorded completion order. If the run ends early, we use its last observed set for every remaining term.
\end{problem}

\section{Framework for IaC Environment Testing}\label{sec:framework}

\begin{figure}[!htbp]
  \centering
  \includegraphics[width=0.90\linewidth]{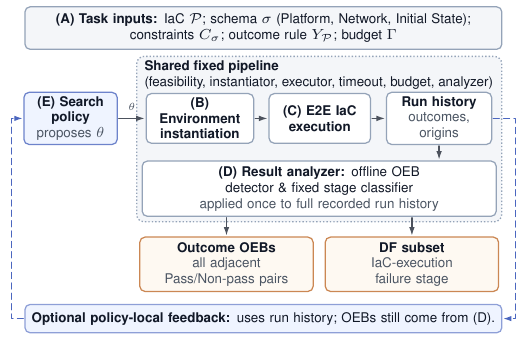}
  \caption{Components of the framework for IaC environment testing.}
  \label{fig:framework}
\end{figure}

The framework in Fig.~\ref{fig:framework} implements budgeted OEB discovery (Problem~\ref{def:budgeted-objective}) for configuration-management IaC.
Given the same user-configurable inputs, each search policy proposes feasible configurations. All policies share the instantiator that builds each environment, the executor that runs the IaC artifact E2E, and the result analyzer that examines the execution history.
Each run's \emph{origin record} identifies its policy and random seed.

\subsection{User-Configurable Inputs}
\label{sec:framework-inputs}

The task inputs (Fig.~\ref{fig:framework}(A)) are artifact $\mathcal{P}$, schema $\sigma$ with fixed value sets, static constraints $C_\sigma$, outcome rule $Y_{\mathcal{P}}$, and execution budget $\Gamma$.
The schema defines the domain and the constraints restrict it. The outcome rule determines how to interpret results, and the budget limits execution attempts. Changing any input changes the task instance and the interpretation of its OEBs.
For each experiment, we fix the container backend and instantiation pipeline for environment construction, along with the executor and timeout policy for deployment. We also fix the outcome check, stage classifier, OEB detector, and replay protocols.

\subsection{Environment Instantiation}

The instantiator (Fig.~\ref{fig:framework}(B)) translates each feasible configuration $\theta \in \llbracket \sigma \rrbracket$ proposed by a search policy into container build and setup artifacts.
Platform fields configure the base image, package manager, interpreter/runtime setup, and repositories. Network fields specify the network mode and the ingress and egress policies. Initial-state fields set up pre-installed packages, services listed in InitialState.running, and occupied ports before the IaC artifact runs.
Instantiation or setup failures of the tested environment are recorded as \textsc{Non-pass} outcomes and can form outcome OEBs. \textsc{Invalid} evaluations are logged \mbox{without entering OEB detection}.

\subsection{E2E IaC Execution}

The executor (Fig.~\ref{fig:framework}(C)) runs the artifact in the instantiated environment.
Although this paper uses Ansible playbooks, the testing task requires only an executable IaC artifact and an outcome rule mapping execution history to \textsc{Pass} or \textsc{Non-pass}. With outcome rules for service availability or idempotence, the same framework could be used to test properties other than deployment completion as reported here.
The executor limits each Ansible playbook command to 10 minutes. It records command status, logs, timeout details, and metadata for stage classification. Every attempted configuration consumes budget, including passes, failures, timeouts, and instantiation errors.
A timeout triggers one automatic re-run. A timeout that persists is recorded as a final timeout (\textsc{Non-pass}).
Without in-place retries, a test-bed fault that persists after one re-run marks the evaluation \textsc{Invalid} and restarts the run, retaining completed valid runs. In the search runs for the main experiment and the comparison with existing methods, the executor retries test-bed faults in place up to twice. A persistent fault then receives a test-bed tag, consumes the execution, and forms no OEB.
A configuration execution and its automatic re-runs count together as one unit of $\Gamma$. Wall-clock runtimes are reported descriptively in Section~\ref{sec:rq2}.

\subsection{Outcome, Failure Stage, and OEB Extraction}

The result analyzer (Fig.~\ref{fig:framework}(D)) applies the outcome rule (Definition~\ref{def:outcome-rule}) to the execution history. For each non-passing configuration, it records a normalized failure signature and failure stage. It runs the shared OEB detector on the accumulated history (Definitions~\ref{def:oeb} and~\ref{def:signature}).
The stage classifier matches fixed rules in order against each non-passing configuration's error label, which encodes timeout and instantiation-stage status. The five stages are environment setup/instantiation, resource or timeout, conservatively excluded IaC failure, deployment failure, and unresolved.
The conservatively excluded class covers errors that can also arise during setup, such as DNS lookup and package post-install failures with a \texttt{POST\_} prefix. The deployment-failure class covers recognized execution errors, such as Ansible, Python, package, or module failures.
Only deployment failures enter the DF subset.
Because no expected-unsupported class exists, package-manager or version incompatibilities remain labeled as deployment failures. Section~\ref{sec:evaluation} bounds this over-inclusion.

\subsection{Policy Independence and Reproducibility}

The six search policies in the main experiment share the environment builder, executor, OEB detector, and classifier. Only their proposal logic (Fig.~\ref{fig:framework}(E)) varies.
In the comparison with existing methods, the adapted Skoll search executes one candidate at a time per run, and base choice executes fixed suites (Section~\ref{sec:algorithms}).
The replication package documents the schema and its value sets, the static-constraint implementation, and the fixed detector, classifier, and normalizer. It identifies the subjects and records the policy and seed for each run.

\section{Search Policies and Baselines for OEB Discovery}\label{sec:search}

EnvScout is our proposed search algorithm for OEB discovery. The five baselines in the main experiment are random sampling (RD), a genetic algorithm (GA), greedy adjacent hill-climbing (GR), OEB-aware greedy search (OG), and an OEB-aware GA (OA). On a separate machine, we compare EnvScout with adapted Skoll search (SKOLL), discover-then-minimize (DTM), and base choice (BC), and OG with SKOLL.

\subsection{EnvScout Algorithm}\label{sec:proposed_algorithm}

Algorithm~\ref{alg:envscout-compact} shows how EnvScout expands passing seeds and responds to failures and stalls.

\begin{algorithm}[!h]\scriptsize
\caption{EnvScout: one manager and\newline $W$ concurrent workers.}
\label{alg:envscout-compact}
\KwInput{$\mathcal P,\sigma,C_\sigma,Y_{\mathcal P},\Gamma$; parameters (Table~\ref{tab:policy-properties})}
\KwOutput{History $\mathcal H$ and its reported OEBs}
\SetKwInput{KwQueues}{Queues}
\KwQueues{$Q_S$: passing seeds; $Q_H,Q_L$: high- and low-priority candidates}
$\mathsf{Initialize}(\mathcal P,\sigma,C_\sigma,\Gamma)$\tcp*[r]{state and startup probes}
\tcp{Manager: generate candidates}
\While{$\mathsf{SearchOpen}(\mathcal H,\Gamma)$}{
  $\mathsf{RecoverStall}(\mathcal H)$\;
  \If{$Q_S\ne\emptyset$}{
    $\mathsf{ExpandSeed}(\mathsf{Pop}(Q_S))$; \textbf{continue}\;
  }
  \If{$\mathsf{CanRefill}(Q_H,Q_L,Q_S)$}{
    $\eta\leftarrow\mathsf{RefillRandom}(\sigma,C_\sigma)$\tcp*[r]{refill result}
    $\mathsf{RecoverEmpty}(\eta)$\tcp*[r]{separate from boundary stall}
  }
}
\tcp{Each worker: select, execute, analyze, update}
\While{$\mathsf{SearchOpen}(\mathcal H,\Gamma)$}{
  $(\theta,p)\leftarrow\mathsf{SelectCandidate}()$\tcp*[r]{$p$: parent, if any}
  \lIf{$\theta=\varnothing\lor\mathsf{Reject}(\theta,p)$}{\textbf{continue}}
  \lIf{$\neg\mathsf{Reserve}(\theta,\Gamma)$}{\textbf{continue}}
  $r\leftarrow\mathsf{Execute}(\mathcal P,\theta)$\tcp*[r]{executor rules of IV-C}
  \lIf{$r.\mathsf{result}=\texttt{SKIP}$}{$\mathsf{Release}(\theta)$; \textbf{continue}}
  $\mathsf{RecordExecution}(\theta,r)$\;
  \If{$r.\mathsf{result}=\texttt{PASS}$}{
    $\mathsf{AddSeed}(\theta,Q_S)$\;
    $\Delta b\leftarrow\mathsf{DetectOnline}(\theta,r)$\tcp*[r]{new OEB count}
    \lIf{$p\ne\varnothing\land\Delta b=0$}{$\mathsf{Saturate}(p,\theta)$}
  }
  \If{$r.\mathsf{result}=\texttt{FAIL}$}{
    $\mathsf{LearnEligibleRule}(\theta,r)$\;
    $\Delta b\leftarrow\mathsf{DetectOnline}(\theta,r)$\;
    $\mathsf{Bridge}(\theta)$\tcp*[r]{guard: OS family not pruned}
    $\mathsf{Repair}(\theta,r)$\tcp*[r]{independent of bridge guard}
  }
}
$\mathsf{JoinWorkers}()$\tcp*[r]{finish reserved executions}
\Return{$\mathcal H,\mathsf{ReportedOEBs}(\mathcal H;\sigma,Y_{\mathcal P})$}
\end{algorithm}

\begin{table}[!b]
\centering
\caption{E2E methods and settings ($\Gamma{=}300$ for search).}
\label{tab:policy-properties}
\fontsize{7.5}{8.5}\selectfont
\renewcommand{\arraystretch}{1.05}%
\setlength{\tabcolsep}{1pt}%
\setlength{\aboverulesep}{0.4ex}%
\setlength{\belowrulesep}{0.5ex}%
\begin{tabular}{>{\raggedright\arraybackslash}m{29pt}>{\centering\arraybackslash}m{20pt}>{\centering\arraybackslash}m{33pt}>{\raggedright\arraybackslash}m{\dimexpr\linewidth-82pt-8\tabcolsep\relax}}
\toprule
\textbf{(A) E2E methods} & \textbf{Local moves} & \textbf{OEB feedback} & \textbf{\emph{Candidate source; role}; parameters} \\
\midrule
EnvScout & yes & yes & \emph{guided pass-seed queues}; task-specific policy; settings in (B). \\
\midrule
\multicolumn{4}{l}{\emph{Search baselines}} \\
RD & no & no & \emph{random feasible configs; global reference}; --- \\
\rowcolor{black!8}
GA & partial & no & \emph{population search; global heuristic}; population 25; tournament 3; uniform crossover; mutation 0.2; elitism 10\% \\
GR & yes & no & \emph{adjacent hill climbing; generic locality}; random restarts; steepest ascent over sampled neighbors \\
\rowcolor{black!8}
OG & yes & yes & \emph{pass seeds + adjacent priority}; field score $\times2.0$/$\times0.8$; initial neighbors/seed $\le10$; further batches $\le5$, each $\le10$ neighbors; each failure expansion: $\le3$ failures, $\le10$ neighbors each \\
OA & partial & yes & \emph{population search + pass-seed neighbors}; population 25; children/parent: 5 (15 stalled); fitness $1+10\times$OEBs \\
\rowcolor{black!8}
SKOLL & yes & no & \emph{neighbors of failures}; one execution at a time per run; concurrent workers across runs \\
DTM & partial & no & \emph{random, then shrink differences}; end episode at first new OEB \\
\midrule
\multicolumn{4}{l}{\emph{Fixed-suite baseline}} \\
BC & yes & no & \emph{one-field members of bases}; $\le$4 bases; suites run once \\
\bottomrule
\end{tabular}
\par\vspace{1pt}
\begin{tabular}{>{\raggedright\arraybackslash}m{0.22\linewidth}>{\raggedright\arraybackslash}m{\dimexpr0.78\linewidth-4\tabcolsep\relax}}
\toprule
\multicolumn{2}{l}{\textbf{(B) EnvScout settings}} \\
\midrule
\textbf{Workers/queues.} & $W{=}25$; $|Q_S|\le q_{\max}{=}10$ waiting seeds, refill while $|Q_H|{+}|Q_L|\le 2W$ \\
\rowcolor{black!8}
\textbf{Per seed.} & all network alternatives; service replacements $\le n_s{=}5$; \mbox{engine changes $\le n_e{=}3$} \\
\textbf{Focus.} & before the first online OEB, $\le F_w{=}5$ concurrent while $|\mathcal H|<F_n{=}30$; $\epsilon{=}0.4$; in focus, $\epsilon'{=}0$ once a \textsc{Pass} exists or while a minimal probe waits, independently of $F_n$ \\
\rowcolor{black!8}
\textbf{Saturation/caps.} & $\kappa{=}10$ per seed, $\kappa_p{=}4$ per OS pair; initial execution cap per OS pair: $c_p{=}\max(12,\lfloor\Gamma/8\rfloor{+}2){=}39$; $c_s{=}\max(2,\lfloor\Gamma/50\rfloor){=}6$ seeds per OS pair and engine \\
\textbf{Stall recovery.} & after $w{=}\max(20,\lfloor\Gamma/15\rfloor){=}20$ executions: $c_s\leftarrow\min(c_s{+}1,c_s^{\max}{=}10)$ and $c_p\leftarrow\min(c_p{+}\delta_s,c_p^{\max})$; $\delta_s{=}5$, $c_p^{\max}{=}50$ \\
\rowcolor{black!8}
\textbf{Empty-batch recovery.} & after $z{=}3$ empty random batches at rejection threshold $r_{\mathrm{rej}}{=}0.75$: zero-\textsc{Pass} recovery if eligible; otherwise $c_p\leftarrow c_p{+}\delta_e$; $\delta_e{=}10$ \\
\textbf{Pruning/bridges.} & prune after $\rho{=}8$ failures with no \textsc{Pass}; bridges/failure $\le n_b{=}3$ \\
\bottomrule
\end{tabular}
\end{table}

Workers share synchronized history $\mathcal H$, queues, caps, and learned rules. $\mathsf{SearchOpen}$ waits during temporary closure and stops at budget or termination. Workers use $\mathsf{Reserve}$ to prevent duplicate executions and budget overruns, then run $\mathsf{Execute}$ under the rules of Section~\ref{sec:framework}-C, including fatal-invalid aborts. $\mathsf{RecordExecution}$ updates results, OS counts and pruning, and $\mathsf{DetectOnline}$ counts new boundaries for feedback. A test-bed-tagged \texttt{FAIL} counts against the budget but cannot be an OEB endpoint. After the workers finish, $\mathsf{ReportedOEBs}$ excludes final timeouts and unrealized network differences before DF filtering (Definition~\ref{def:signature}).

$\mathsf{Initialize}$ clears $\mathcal H,Q_S,Q_L$ and initializes caps and counters. Without a user default, $Q_H$ starts with 21 probes in random OS order across seven OS family/version pairs, each supporting multiple engines. On the lowest compatible engine for each pair, the minimal probe uses the first network values and an empty initial state, while two boundary-zone probes each vary the network, service, package and port. $\mathsf{ExpandSeed}$ alternates neighbor kinds, adding unseen feasible neighbors subject to seed caps, saturation and per-field limits (Table~\ref{tab:policy-properties}(B)). It tries network and engine values farthest first in schema order and changes the runtime when an engine change requires it. Within queue limits, $\mathsf{CanRefill}$ allows refill only if $|Q_H|<W$ and $|Q_S|<q_{\max}$, with probability one for empty $Q_S$ and $\epsilon$ otherwise.

$\mathsf{SelectCandidate}$ manages focus slots and chooses $Q_L$ with probability $\epsilon'$ or $Q_H$ otherwise, trying the other queue if the first is empty. In $Q_H$, seed neighbors, bridges and repairs come first, followed in order by minimal, boundary-zone, saturated-OS-pair and stall candidates. Generation checks static constraints, and $\mathsf{Reject}$ checks duplicates, learned constraints, OS pruning and caps before execution. Before adding a pass to $Q_S$, $\mathsf{AddSeed}$ checks that fewer than $q_{\max}$ seeds are waiting. For passing children with $\Delta b=0$, $\mathsf{Saturate}$ increments the parent and OS-pair counters. A parent count above $\kappa$ retires the seed and drops its queued children, while an OS-pair count above $\kappa_p$ lowers the priority of seed neighbors on that pair.

After an eligible non-transient pre-IaC failure, $\mathsf{LearnEligibleRule}$ blocks all or part of the configuration (e.g., the OS family and package manager for a mismatch). $\mathsf{Bridge}$ selects the nearest pass on the same OS family/version by summing Jaccard distances between lists (one for two empty lists) and mismatches elsewhere. It copies one differing network or initial-state field from the failure into that pass per probe ($\le n_b$ feasible unseen probes). Repairs substitute a missing non-platform value named by the error and remain subject to $\mathsf{Reject}$. After each window of at least $w$ executions, the manager resets the stall checkpoint. If the window contained no new online OEB, it updates the caps (Table~\ref{tab:policy-properties}(B)) and probes passes with service changes, network changes or platform changes to another OS pair (cascades). An empty batch counts toward recovery if the fraction of attempts rejected as duplicates or redundant is $\ge r_{\mathrm{rej}}$ (20 attempts, or 200 with empty queues after a qualifying batch). A nonempty batch or recovery resets this count. If all families are pruned without a pass, one-time recovery bypasses family and OS-pair caps.\looseness=-1

\noindent\textbf{Worked example (observed).}
Table~\ref{tab:worked-example} shows how EnvScout found two OEBs, with executions numbered in completion order.
Of the 65 EnvScout runs in the main experiment (300 executions each), 52 found an OEB, and in 50 of those runs a minimal probe was the earlier endpoint of the first OEB.

\begin{table}[!htbp]
\centering
\caption{Selected executions from EnvScout's third ansible-role-nginx run in the main experiment.}
\label{tab:worked-example}
\footnotesize
\setlength{\tabcolsep}{2.5pt}%
\begin{tabular}{@{}>{\raggedleft\arraybackslash}p{0.065\linewidth}>{\raggedright\arraybackslash}p{0.16\linewidth}>{\raggedright\arraybackslash}p{0.10\linewidth}>{\raggedright\arraybackslash}p{\dimexpr0.675\linewidth-6\tabcolsep\relax}@{}}
\toprule
\textbf{No.} & \textbf{Candidate} & \textbf{Result} & \textbf{Observation} \\
\midrule
2 & Minimal probe & Pass & EnvScout records the Ubuntu~24.04 pass ($\mathsf{RecordExecution}$) and adds it as a seed ($\mathsf{AddSeed}$). \\
\addlinespace[2pt]
7 & Network neighbor & Fail & The first OEB~$(2,7)$ ends the focus phase. Only \texttt{Network.networkMode} changes, from \texttt{bridge} to \texttt{isolated}. \\
\addlinespace[2pt]
111 & Random & Fail & A package download failure triggers three bridge probes from passing configuration~96. Probes~148 and~161 pass. \\
\addlinespace[2pt]
167 & Bridge probe & Fail & OEB~$(96,167)$. \texttt{Network.egressPolicy} alone changes from \texttt{web} to \texttt{deny\_all}. \\
\bottomrule
\end{tabular}
\end{table}

\subsection{E2E Baselines}\label{sec:algorithms}

A non-systematic survey of IaC and configuration-testing tools found none targeting adjacent outcome boundaries (they target crashes, idempotence, or coverage). We adapt Skoll's published neighbor search~\cite{memon2004icse} to compare expansion from failing configurations with EnvScout's expansion from passing seeds.
Only the proposal logic varies in the main experiment (Table~\ref{tab:policy-properties}).
GA and GR score a pass as 1. For a failure, they divide its error-type weight (0 to 20) by one plus the count of the same recorded error label through the current generation (GA) or in earlier executions (GR). Weights $\le0.1$ are used directly. GA adds a fixed 39 to failure scores (0.5 for each of the 78 field pairs).
OG explores one-field neighbors of passing seeds and can expand failing neighbors. A field gains priority when it forms an OEB and loses priority otherwise. OA ranks passing seeds by OEBs formed and enters stalled mode after five generations without a new OEB. The fitness ($1+10\times$OEBs) is flat until a seed forms an OEB: every passing seed scores 1, and tournament selection chooses among them at random. OA can still find OEBs because each generation executes one-field neighbors of the chosen seeds without scoring them first, and a neighbor that fails can form an OEB with its seed. From then on, the tournament favors that seed. Leftover slots go to random configurations. Before the first pass there is no seed to expand, so OA uses crossover and mutation instead. A failure before IaC execution then scores by the container-build steps in its log, and all other configurations get the same fixed score.

\noindent\textbf{Comparison with existing methods.}
We ran SKOLL five times per playbook.
DTM samples randomly until finding a pass and a failure, then shrinks their difference using the delta-debugging minimization algorithm (ddmin)~\cite{zeller2002tse} against the passing base under the search budget. DTM retains a reduction if the subset still fails. Each episode stops at the first new OEB once in-flight executions finish, so results need not be 1-minimal (reverting one changed field can still fail). DTM never proposes empty initial-state fields.
Base choice (BC) tests single-field changes around rule-derived bases, including the playbook family's oldest and newest compatible platforms (Table~\ref{tab:policy-properties}(A)). These suites omit empty runtimes and primary-Python replacements. For the main comparison, we used only bases chosen independently of execution outcomes (up to three per playbook).
We model BC's mean executions to the first OEB, capped at 100, over complete suites (bases in sequence, members uniformly at random). We do not estimate its discovery-curve area.

\subsection{Coverage Comparator}

We use the Pairwise Independent Combinatorial Tool (PICT)~\cite{pict} to generate fixed suites covering value combinations across two parameters (PICT-2) or three (PICT-3).
We count tuple coverage and one-field pairs offline in each suite's first 300 generated cases, matching the search budget. Separately, per playbook, we execute all 385 distinct endpoints of the complete 3-way suite's 256 one-field pairs, with a limit of 10 minutes per Ansible execution, and apply the same OEB detector to the first 300 cases in a post hoc pair-first ordering. This ordering puts adjacent-pair endpoints first and preserves the generated order within each group.
We ask whether high coverage of $t$-parameter combinations coincides with OEB evidence; this does not evaluate PICT's general coverage value.
For seed 42, the first 300 generated cases in each suite contain no adjacent pair. We count any difference within PICT's sets of up to three elements per initial-state field as one field difference.
We check offline whether other random seeds or an adapted coverage-first prioritization~\cite{bryce2007test} put one-field pairs in the first 300 test cases.

\section{Evaluation}\label{sec:evaluation}

\subsection{Research Questions}

Four questions test our main claim that EnvScout discovers boundaries early under expensive execution (Table~\ref{tab:overview}).
\textbf{RQ1 (Evidence):} which OEBs do we observe, at what stage do their non-passing configurations fail, and how consistently do three human annotators and the stage classifier label the failure stage?
\textbf{RQ2 (Early discovery):} under a fixed budget, how early does EnvScout find the first OEB compared with the five search baselines?
\textbf{RQ3 (Coverage vs.\ boundary):} does high $t$-way combinatorial coverage coincide with OEB evidence?
\textbf{RQ4 (Existing methods):} how early does EnvScout find the first OEB compared with an adapted Skoll method, base choice and discover-then-minimize?
RQ2 tests this claim on the OEB evidence characterized in RQ1, while RQ3, RQ4, and the preflight examples bound interpretation.

\subsection{Evaluation Design}

\begin{table}[!htbp]
\centering
\caption{Experiments and test machines (Hosts~A, B and~C).}
\label{tab:overview}
\fontsize{7}{8.2}\selectfont
\renewcommand{\arraystretch}{1.0}
\setlength{\tabcolsep}{2.5pt}\setlength{\aboverulesep}{0.3ex}\setlength{\belowrulesep}{0.5ex}%
\begin{tabular}{@{}>{\raggedright\arraybackslash}m{\dimexpr0.17\columnwidth-1.6\tabcolsep\relax}>{\raggedright\arraybackslash}m{\dimexpr0.31\columnwidth-1.6\tabcolsep\relax}>{\raggedright\arraybackslash}m{\dimexpr0.19\columnwidth-1.6\tabcolsep\relax}>{\raggedright\arraybackslash}m{\dimexpr0.25\columnwidth-1.6\tabcolsep\relax}>{\centering\arraybackslash}m{\dimexpr0.08\columnwidth-1.6\tabcolsep\relax}@{}}
\toprule
\textbf{Experiment} & \textbf{Methods} & \textbf{Budget} & \textbf{Claim} & \textbf{Host} \\
\midrule
RQ1, RQ2 & EnvScout vs.\ OG, GR, OA, GA, RD; five repetitions & 300; tests on first 100 & which OEBs appear; how early EnvScout finds the first & A \\
\midrule
RQ3 & PICT-3 pair-first cases (recorded outcomes); first 300 test cases of PICT-2, PICT-3 and offline selections (counted) & 300 cases analyzed & whether high $t$-way coverage coincides with adjacent pairs; which pairs form OEBs & C \\
\midrule
RQ4 & EnvScout vs.\ SKOLL, DTM, BC; OG vs.\ SKOLL & 300, first 100 (BC: suites once) & how EnvScout compares with existing methods & B \\
\midrule
Repeatability & first three OEBs per EnvScout run with a discovery (52 runs) & once per configuration & whether both outcomes recur & A \\
\midrule
Stage labels & three annotators, 100 events from recorded logs & --- & classifier agreement & --- \\
\midrule
Puppet & EnvScout on nine modules & 100 & the task works on a second backend & C \\
\bottomrule\addlinespace[0.8ex]
\multicolumn{5}{@{}>{\raggedright\arraybackslash}p{\columnwidth}@{}}{Hosts (Ubuntu 22.04 LTS): A 2$\times$Xeon Gold 6330 (56 cores, 503\,GB); B Threadripper 9970X (32 cores, 62\,GB); C 4$\times$Xeon Gold 5222 (16 cores, 62\,GB).} \\
\end{tabular}
\end{table}

\subsubsection{Subjects and Operational-Environment Schema}
We evaluate 13 public Ansible playbooks from five repositories across four owner groups, covering web-facing, application/content, database, monitoring, messaging, system, development, and file-service deployments with 2--52 tasks and 27--812 lines of code (Table~\ref{tab:subjects}, full inventory in the replication package).
Tasks count module actions in the entry playbook and local roles, excluding include directives. Lines of code (LOC) cover their Ansible YAML files.
For playbooks A04 and A05, we run the repository-declared playbook (Section~\ref{sec:execution-validity}); A05 copies a bundled web-page archive because its original download URL no longer responds.
No execution of A07 or A08 passes: A07 fails on an unreachable EPEL~7 release package on CentOS~7 and at its first package task on the other images, while A08 targets CentOS~6, whose packages no schema image provides. We retain A08 to verify that no method reports an OEB when no configuration can pass.

\begin{table}[!htbp]
\centering
\caption{Subject playbooks.}
\label{tab:subjects}
\footnotesize
\renewcommand{\arraystretch}{1.0}
\begin{tabular*}{\columnwidth}{@{\extracolsep{\fill}}lllrr@{}}
\toprule
\textbf{ID} & \textbf{Playbook} & \textbf{Owner} & \textbf{Tasks} & \textbf{LOC} \\
\midrule
A01 & ansible-role-nginx & geerlingguy & 27 & 413 \\
A02 & grafana-install & devopshobbies & 5 & 31 \\
A03 & redis-install & devopshobbies & 4 & 35 \\
A04 & rabbitmq-install & devopshobbies & 11 & 89 \\
A05 & nginx-install & devopshobbies & 19 & 180 \\
A06 & apache-install & devopshobbies & 11 & 106 \\
A07 & tomcat-standalone & ansible & 22 & 91 \\
A08 & wordpress-nginx & ansible & 28 & 132 \\
A09 & ansible-role-mysql & geerlingguy & 52 & 812 \\
A10 & create-cronjob & devopshobbies & 2 & 27 \\
A11 & install-apache2 & thesheff17 & 7 & 45 \\
A12 & install-golang & thesheff17 & 6 & 50 \\
A13 & install-samba & thesheff17 & 5 & 44 \\
\bottomrule
\end{tabular*}
\end{table}

Table~\ref{tab:schema} summarizes the operational-environment schema, whose value sets and static constraints serve as artifact-level inputs fixed before execution, with full enumerations and constraints provided in the replication package.
Of the 13 schema fields, four are list-valued (Platform.runtime and InitialState.\{running, preInstall, occupiedPorts\}) and compared as sets.
SKOLL and BC operate over a narrower single-field mutation catalog restricted to value replacements and single-element list additions or removals.

\begin{table}[!htbp]
\caption{Operational-environment schema (pool sizes before static-constraint filtering).}
\label{tab:schema}
\centering
\fontsize{7.3}{8.3}\selectfont
\renewcommand{\arraystretch}{1.0}
\setlength{\tabcolsep}{3pt}
\begin{tabular}{@{}>{\raggedright\arraybackslash}p{0.21\columnwidth}>{\raggedright\arraybackslash}p{\dimexpr0.79\columnwidth-2\tabcolsep\relax}@{}}
\toprule
\textbf{Field group} & \textbf{Schema fields, pool sizes, and constraints} \\
\midrule
Platform image &
\texttt{osFamily}(3), \texttt{osVersion}(8), \texttt{architecture}(1); family-version constraints select the base image ($\Phi$). \\
\addlinespace[2pt]
Package context &
\texttt{package.mgr}(3), \texttt{extraRepos}(5); manager/repo/family/version compatibility ($\Phi$). \\
\addlinespace[2pt]
Execution runtime &
\texttt{engine}(7), \texttt{runtime}; Python (6 choices) plus optional auxiliary runtimes (11-item pool; $\Phi$). \\
\addlinespace[2pt]
Network ($\mathcal{N}$) &
\texttt{networkMode}(3), \texttt{ingressPolicy}(3), \texttt{egressPolicy}(4); pre-execution container network profile; host mode realized as bridge; ingress recorded only; egress restricted only where enforced; the DNS-blocked policy blocks only name lookups. \\
\addlinespace[2pt]
Initial State ($\mathcal{I}$) &
\texttt{InitialState.running/\allowbreak preInstall/\allowbreak occupiedPorts} (8/15/19); set before the playbook runs. \\
\bottomrule
\end{tabular}
\end{table}

The static constraint function removes incompatibilities before execution, including OS-family/version and package-manager/family mismatches, unsupported repository choices, and incompatible OS/Python or Ansible-core/Python combinations.
It has 29 rule entries in five tables; Section~\ref{sec:threats} discusses them as a limitation.
It does not remove dynamic deployment failures: after a feasible attempt, instantiation failures of the tested environment, timeouts, and playbook failures are retained as \textsc{Non-pass} outcomes and classified by failure stage; only a fault of the test bed outside the candidate is \textsc{Invalid}.
The outcome check returns \textsc{Pass} only when the target is generated, the container and its declared running services are built and started, Ansible availability is verified, the playbook is copied, and Ansible completes without failed/unreachable tasks under the executor's timeout policy, with at least one task banner and exactly one \texttt{PLAY RECAP} that reports zero failed and zero unreachable hosts.

\subsubsection{Execution Validity}\label{sec:execution-validity}
Except for the blinded stage-label sample and merged patches, all results built on Ansible \textsc{Pass}/\textsc{Non-pass} outcomes follow the rules above.
Our experiments prepare dependencies for nine playbooks (including A04 and A05), label each failure by its failing task, and realize Python~3.11 on Ubuntu~22.04 as 3.11.0rc1. They also let \mbox{EnvScout} continue when every OS family is pruned prior to any \textsc{Pass}, with recovery activated in 15 of 65 Host~A runs.
Artifact downloads pull from local caches and mirrors first with a checksum-verified, logged upstream fallback, while network-blocked candidates get no cached file. Full executor settings appear in the replication package, including exact ansible-core versions and unsafe-I/O \texttt{dpkg} on Debian-family images.\looseness=-1

\subsubsection{Evaluation Protocols and Controls}
On Host~A, we evaluate each policy (EnvScout, RD, GA, GR, OG, and OA) across the 13 playbooks for five repetitions each (each \emph{run}: 300-execution budget, 25 workers, seed derived from one master seed). All policies share the same instantiation pipeline, executor, timeout rule, outcome check, OEB detector, and stage classifier, and RQ1 and the RQ2 tests analyze the first 100 recorded executions of each run.
For RQ3, we measure tuple coverage and count one-field pairs offline for PICT-2 and PICT-3. We apply the shared OEB detector to the recorded outcomes of the pair-first PICT-3 cases.
For RQ4, EnvScout, OG, SKOLL, and DTM each completed five repetitions per playbook on Host~B under the same executor, detector, classifier, and 300-execution budget (first 100 executions analyzed). We compare EnvScout with SKOLL, DTM and BC, and OG with SKOLL.

\subsubsection{Metrics and Statistical Analysis}\label{exp:metrics}\label{sec:statistical-analysis}
We report outcome OEBs, DF-OEBs, boundary signatures, the empirical proportion of runs that discover an OEB, and RMST to first discovery.
For a run, let $T$ be the execution count at which the first outcome OEB (or first DF-OEB) is observed, counted in the order in which the run's history records completed executions.
RMST@$\tau$ (restricted mean survival time on the execution-count scale), the mean of $\min(T,\tau)$ over runs, summarizes budgeted cost to first discovery (lower is earlier) by assigning $\tau$ to runs without discovery.
In RMST@100, runs not discovering before 100 (later discoveries or none within the 300-execution budget) contribute 100.
The main experiment uses a budget of 300 executions per run and a reporting horizon of 100 executions for early discovery.
AUC@$\tau$ (area under the OEB discovery curve, divided by $\tau$), the mean over executions $1,\dots,\tau$ of the outcome-OEB instances observed so far, also counts OEBs after the first and weights earlier ones more.
AUC assesses the cumulative objective of Problem~\ref{def:budgeted-objective} at the reporting horizon; RMST isolates first discovery.
We reapplied the OEB detector and stage classifier to stored execution histories.
To check repeatability, we reran the IaC artifact once per configuration in each selected OEB and compared both outcomes with the originals.

Main comparisons treat playbooks as paired units, with subject-level RMST@100 to the first outcome OEB as the primary metric for RQ2 and RQ4 and AUC@100 and the DF view as secondary measures.
We report mean paired differences, 95\% paired bootstrap confidence intervals (CIs) over playbooks, and Wilcoxon signed-rank $p$ values across comparison families prespecified for RMST, applying Holm's step-down adjustment controlling family-wise error without assuming independence. RQ2 compares EnvScout against five comparators ($m{=}5$), RQ4 compares it against SKOLL, BC, and DTM ($m{=}3$), and OG$-$SKOLL forms its own family ($m{=}1$, unadjusted exact $p$). For exploratory AUC@100, we used the same tests and families, assigning $p{=}1$ to BC solely for the Holm adjustment.
A contrast is statistically established when its Holm-adjusted two-sided exact Wilcoxon $p\le0.05$ and its mean difference agrees in direction with the signed ranks. With five differing playbooks, the smallest two-sided $p$ is $2/2^5=0.0625$. We report unadjusted bootstrap CIs to describe uncertainty in the mean differences. A non-significant result does not establish equivalence. We also report Vargha--Delaney $\hat{A}_{12}$ over same-playbook run pairs (excluding BC), where values above 0.5 mean the first-named method reaches the first OEB earlier or achieves a larger AUC more often.

Only valid runs enter analysis; the executor rules for test-bed faults and in-place retries determine validity (Section~\ref{sec:framework}). Runs with 5\% or more final-timeout rows are reported. Final-timeout rows form no OEB in any reported measure. Nine Host~B EnvScout test-bed failures (eight Golang, one Samba) occur after execution 100 and count only toward the budget. A rule fixed before analysis excludes network-only pairs whose changed setting was ineffective on the failing side (e.g., host and bridge modes both used a bridge). Retaining these network pairs left each run's contribution to RMST@100 unchanged across all 650 search runs on Hosts~A and~B.

\subsection{RQ1: OEB Observability and Failure Stage}
\label{sec:rq1}

Outcome OEBs are the primary task measure; DF-OEBs are the classifier-defined diagnostic subset whose non-passing configuration is classified as IaC-execution evidence.

\begin{table}[!htbp]
\caption{RQ1 OEB failure stages and diversity.}
\label{tab:rq1-provenance}
\centering
\footnotesize
\renewcommand{\arraystretch}{1.0}
\begin{tabular*}{\columnwidth}{@{\extracolsep{\fill}}lrr@{}}
\toprule
\textbf{(A) Failure-stage view/class} & \textbf{OEB inst.} & \textbf{Share} \\
\midrule
Deployment failure by fixed stage classifier & 2,500 & 71.9\% \\
Unresolved & 7 & 0.2\% \\
Conservatively excluded cases & 922 & 26.5\% \\
Environment setup/instantiation & 50 & 1.4\% \\
Resource or timeout & 0 & 0.0\%
\\
\end{tabular*}
\par\vspace{3pt}
\setlength{\tabcolsep}{2.5pt}
\begin{tabular*}{\columnwidth}{@{\extracolsep{\fill}}lrrrrr@{}}
\toprule
\textbf{(B) Group} & \textbf{Out. OEBs} & \textbf{Out. B/E/F} & \textbf{DF-OEBs} & \textbf{DF B/E/F} & \textbf{Top-5} \\
\midrule
All & 3,479 & 99/12/8 & 2,500 & 76/7/7 & 47.0\% \\
EnvScout & 1,333 & 32/9/7 & 1,002 & 26/6/7 & 52.3\% \\
Comparators & 2,146 & 96/12/8 & 1,498 & 73/7/7 & 44.1\%
\\
\bottomrule
\end{tabular*}

\par\smallskip
{\footnotesize
\begin{tabular}{@{}>{\raggedright\arraybackslash}p{\linewidth}@{}}
\emph{Note.} Counts are OEB instances. B, E and F count distinct boundary signatures $(u,v,e)$, error signatures $e$ and changed fields $u$, respectively (Definition~\ref{def:signature}); Top-5: outcome-OEB share of the five most frequent boundary signatures. \\
\end{tabular}}
\end{table}

Table~\ref{tab:rq1-provenance} summarizes OEBs extracted from the first 100 recorded executions across all six policies on 13 playbooks.
The \emph{All} row pools all six policies, whereas \emph{Comparators} pools RD, GA, GR, OG, and OA. The observed outcome-OEB set is not dominated by environment setup or instantiation failures, and the underlying logs cover 99 observed boundary signatures $(u,v,e)$ and 12 normalized error signatures (76 and 7 after DF filtering), most frequently involving Network.egressPolicy, InitialState.running, and Network.networkMode edits and ANSIBLE\_ERROR and DNS\_LOOKUP\_FAILED error signatures, with unresolved cases reported separately\unskip. ANSIBLE\_ERROR denotes a task failure with no more specific class.
Environment setup and instantiation represent 1.4\% of observed OEB instances overall and only 4 of 1,333 EnvScout OEB instances, while the top-five boundary signatures account for 47.0\% of outcome-OEB instances overall and 52.3\% for EnvScout.

\noindent\textbf{Which boundaries are found.} Of the 99 distinct boundary signatures pooled across playbooks, 17 involve network or port state, 14 involve the platform toolchain, and 68 involve other initial-state fields. In the first 100 executions per run, 121 playbook-specific changes from an OEB's passing to failing value also occurred between adjacent passing configurations of the same playbook. \texttt{Platform.osVersion} alone produced 6 error signatures, which need not reflect distinct root causes.

Because the DF subset is classifier-defined, we validate its stage labels with three annotators who independently labeled a blinded 100-event log sample using the coding guide, reaching Fleiss' $\kappa=0.809$ for failure stage and $0.756$ for the DF/other view. One annotator matched all 100 classifier labels. Majority labels were not adjudicated. Against the 2-of-3 failure-stage majority, the classifier agreed at Cohen's $\kappa=0.947$ across failure stages and $\kappa=0.937$ for the DF/other view, with a 60/3/0/37 breakdown (60 both DF, 3 classifier-only/false inclusions, 0 majority-only/false exclusions, and 37 both non-DF). All three disagreements were classifier-only inclusions involving \texttt{PKG\_MGR\_MISMATCH} errors that the majority judged to be expected compatibility limits.

\begin{rqanswer1}
In 71.9\% of observed OEBs, the non-passing configuration was classified as failing during IaC execution, and in 1.4\% during setup or instantiation. Across 8 changed fields and 99 boundary signatures, the changed field alone does not identify the failure, so OEBs have to be found by execution.
\end{rqanswer1}

\subsection{RQ2: E2E Early Discovery by EnvScout}
\label{sec:rq2}

\begin{figure}[!htbp]
\centering
\includegraphics[width=\columnwidth]{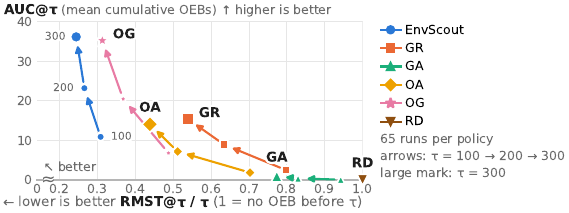}
\caption{RQ2 policy means of RMST@$\tau$/$\tau$ and AUC@$\tau$ at\newline $\tau$ = 100, 200, 300 executions.}
\label{fig:rq2-rmst100}
\end{figure}

Fig.~\ref{fig:rq2-rmst100} averages 65 runs per policy. The horizontal axis gives RMST as a fraction of the horizon (0.3 at $\tau{=}100$ means 30 executions).
The replication package retains per-execution configurations and outcomes, OEB totals, and discovery curves, and a recount of the recorded labels reproduced the outcome-OEB counts in all 390 runs.

\begin{table}[!htbp]\footnotesize
\caption{RQ2 paired contrasts at 100 executions.}
\label{tab:rq2-subject-contrasts}
\centering
\setlength{\tabcolsep}{2.5pt}
\renewcommand{\arraystretch}{1.08}
\fitcolumn{%
\begin{tabular}{@{}lccc|ccc@{}}
\toprule
\textbf{Comp.} & \textbf{RMST $\Delta$ [95\% CI]} & \textbf{$p$} & \textbf{$\hat{A}_{12}$} & \textbf{AUC $\Delta$ [95\% CI]} & \textbf{$p$} & \textbf{$\hat{A}_{12}$} \\
\midrule
OG & $-$17.9 [$-$29.0, $-$8.1] & 0.01 & 0.82 & 4.1 [2.2, 6.1] & 0.01 & 0.78 \\
GR & $-$49.0 [$-$65.2, $-$30.7] & 0.01 & 0.83 & 8.4 [4.9, 11.7] & 0.01 & 0.83 \\
OA & $-$39.5 [$-$52.6, $-$25.5] & 0.01 & 0.88 & 9.0 [5.5, 12.3] & 0.01 & 0.88 \\
GA & $-$63.4 [$-$81.3, $-$43.3] & 0.01 & 0.88 & 10.8 [6.8, 14.7] & 0.01 & 0.88 \\
RD & $-$69.2 [$-$89.5, $-$48.1] & 0.01 & 0.88 & 10.9 [6.8, 14.7] & 0.01 & 0.88
\\
\bottomrule
\end{tabular}}

\par\smallskip
{\footnotesize
\begin{tabular}{@{}>{\raggedright\arraybackslash}p{\linewidth}@{}}
\emph{Note.} $\Delta$ = EnvScout $-$ comparator; RMST: negative = earlier; AUC: positive = more or earlier OEBs. CIs: 95\% paired bootstrap, not adjusted; $p$: Holm-adjusted per measure ($m{=}5$). \\
\end{tabular}}
\end{table}

By execution 100, the discovery counts (runs with outcome OEBs/runs with DF-OEBs) were EnvScout 50/50 of 65, OG 48/41 of 65, GR 25/19 of 65, OA 41/35 of 65, GA 13/12 of 65, and RD 0/0 of 65.
On RMST@100, EnvScout recorded outcome/DF values of 30.78/32.97 executions, versus comparator ranges of 48.71--100.00 (outcome) and 59.08--100.00 (DF).
Table~\ref{tab:rq2-subject-contrasts} gives the paired contrasts with all five baselines, including RD and GA, which do not target adjacent pairs.

Three Host~A RabbitMQ runs exceeded 5\% final timeouts. EnvScout repetitions 2 and 3 had 38/300 each (12.67\%) and GR repetition 4 had 25/300 (8.33\%). We retained the runs and excluded timeout endpoints.

\begin{rqanswer2}
Within the first 100 executions, EnvScout reached the first OEB earlier than all five search baselines, including OG and OA, which use the same OEB feedback. This advantage points to differences in how the policies propose candidates.
\end{rqanswer2}

\noindent\textbf{Feedback in real runs.} From the origin and run logs of each RQ2 EnvScout run over all 300 executions, 52 of the 65 runs executed at least one bridge candidate (median 15 per run), 12 executed at least one stall-probe or cascade candidate, 52 logged a stall-check window with a new OEB, and 11 logged \mbox{a saturation skip or drop}.
Network neighbors completed the first OEB in 34 runs, engine neighbors in 6, service neighbors in 3, repairs in 5, and minimal probes in 4. No random candidate completed any OEB.

\noindent\textbf{Execution cost.} On Host~A, an EnvScout execution took a median of 5.7~min, and the first 100 executions of an EnvScout run completed in a median of 42.8~min. We compare policies by execution count because build caches persist between runs and affect runtime.

\subsection{RQ3: Combinatorial Coverage Versus OEB Evidence}
\label{sec:rq3}

Table~\ref{tab:rq3-coverage-boundary} counts one-field pairs among the first 300 cases of each ordering and measures tuple coverage over 62 nonconstant parameters (nine scalars and 53 Boolean list-element factors). We varied PICT's random tie-breaking across 20 further seeds. For seed~42, coverage-first greedily selects cases covering the most new tuples. Pair-first places endpoints of one-field pairs first, preserving generated order within each group.
No ordering of the seed-42 2-way suite can form an OEB, whereas the 256 pairs of the 3-way suite span 385 test cases with the first pair completed at position 1,719 in generated order.\looseness=-1

\begin{table}[!htbp]
\caption{PICT coverage and boundary evidence.}
\label{tab:rq3-coverage-boundary}
\centering
\footnotesize
\setlength{\tabcolsep}{4pt}
\fitcolumn{%
\begin{tabular}{@{}lrrrr@{}}
\toprule
 & \multicolumn{2}{c}{\textbf{2-way suite}} & \multicolumn{2}{c}{\textbf{3-way suite}} \\
\cmidrule(lr){2-3}\cmidrule(l){4-5}
\textbf{First 300 test cases} & \textbf{Coverage} & \textbf{Pairs} & \textbf{Coverage} & \textbf{Pairs} \\
\midrule
PICT, seed 42 & 97.24\% & 0 & 81.60\% & 0 \\
20 other seeds & 96.6--97.4\% & 0--1 & 81.4--82.2\% & 0 \\
Coverage prioritized~\cite{bryce2007test} & 100\% & 0 & 94.66\% & 0 \\
Pair-first prioritized & 97.24\% & 0 & 62.58\% & 189 \\
\midrule
Whole suite & \multicolumn{2}{r}{525 cases, 0 pairs} & \multicolumn{2}{r}{9,319 cases, 256 pairs} \\
300 cases, analyzed & \multicolumn{2}{r}{---} & \multicolumn{2}{r}{12 OEBs, 4 playbooks} \\
\bottomrule
\end{tabular}}
\end{table}

The first 300 cases in generated order cover most tuples in both seed-42 suites but contain no one-field pair.
Of the 42 selections from other seeds or coverage-first ordering, only one contains an adjacent pair, with unknown outcomes. The pair-first ordering puts 189 of the 3-way suite's 256 pairs in the first 300 cases.
The 300 pair-first test cases formed 12 OEBs on 4 of 13 playbooks. EnvScout averaged approximately 912 OEBs per complete repetition of 300 executions per playbook, with OEBs on 10--11 playbooks.

\begin{rqanswer3}
No. A suite can reach high $t$-way coverage and still contain no two test cases that differ in exactly one field, which an OEB requires. Conversely, an executed adjacent pass/non-pass pair establishes an OEB even when many tuples remain uncovered.
\end{rqanswer3}

\subsection{RQ4: Comparison with Existing Methods}\label{sec:rq4}
In RQ4 (Table~\ref{tab:rq4-external}), SKOLL ran one execution at a time per run with up to 22 concurrent runs.
EnvScout, OG and DTM used 25 workers per run (Section~\ref{sec:discussion}). On Host~B, EnvScout found an OEB in 50 of 65 runs by execution 100 (RMST@100 30.5, AUC@100 10.7).
Ten playbooks had BC-suite signatures, which cover only single-field neighbors of bases. By execution 100 of each repetition, EnvScout rediscovered all such signatures on five playbooks, some on four, and none on one.\looseness=-1

\begin{rqanswer4}
EnvScout (ES) reached the first OEB earlier than all three existing methods (SKOLL, DTM, and BC). OG was also earlier than SKOLL, so the gap to SKOLL is not specific to EnvScout.
\end{rqanswer4}

\begin{table}[!htbp]
\centering
\caption{RQ4 contrasts at 100 executions.}
\label{tab:rq4-external}
\footnotesize
\setlength{\tabcolsep}{1.95pt}
\renewcommand{\arraystretch}{1.08}
\fitcolumn{%
\begin{tabular}{@{}lccc|ccc@{}}
\toprule
\textbf{Contrast} & \shortstack{\textbf{RMST $\Delta$}\\\textbf{[95\% CI]}} & \textbf{$p$} & \textbf{$\hat{A}_{12}$} & \shortstack{\textbf{AUC $\Delta$}\\\textbf{[95\% CI]}} & \textbf{$p$} & \textbf{$\hat{A}_{12}$} \\
\midrule
ES$-$SKOLL & $-$50.1 [$-$68.4, $-$30.0] & 0.01 & 0.70 & 9.1 [5.6, 12.6] & 0.01 & 0.85 \\
ES$-$DTM & $-$30.2 [$-$41.5, $-$18.8] & 0.01 & 0.88 & 5.4 [3.1, 7.8] & 0.01 & 0.84 \\
ES$-$BC & $-$27.8 [$-$47.3, $-$10.2] & 0.01 & --- & --- & --- & --- \\
OG$-$SKOLL & $-$30.4 [$-$45.0, $-$15.6] & 0.01 & 0.67 & 5.2 [2.7, 7.9] & $<$0.01 & 0.79 \\
\bottomrule
\end{tabular}}

\par\smallskip
{\footnotesize
\begin{tabular}{@{}>{\raggedright\arraybackslash}p{\linewidth}@{}}
\emph{Note.} RMST: negative = first-named method earlier; AUC: positive = more or earlier OEBs. $p$: Holm-adjusted per family and measure (OG$-$SKOLL: $m{=}1$); BC executed each suite once and reports only modeled RMST. \\
\end{tabular}}
\end{table}

\subsection{Examples}
\label{sec:diagnostic-case}

We tested a preflight check on both sides of three DF-OEBs: ansible-role-nginx on InitialState.occupiedPorts (one list element, 22 to 80), install-golang on Network.networkMode (one scalar, bridge to isolated), and install-samba on Platform.runtime (Python 3.10 to 3.11). On Host~C, both outcomes recurred for nginx and install-golang in 3/3 replays each, and the check rejected the failing side up front while the passing side still passed. Both install-samba configurations passed in a separate Host~C replay without the Python interpreter override.

Maintainers of public GitHub projects merged three patches we proposed after observing playbook failures (install-apache2, redis-install, and grafana-install). Error messages led us to the affected tasks. Unpatched, all three failed in replays. Patched, two passed, and the third failed later at service start.

On Host~A, 52 of 65 EnvScout runs found OEBs. We reran the first three per run. Both outcomes recurred in all 156 pairs.

\par\smallskip
\noindent\textbf{Portability check on Puppet.}
Using a 13-field schema, EnvScout tested nine public Puppet modules for 100 executions each and found an OEB in all nine.
This check only shows that the task and executor transfer to a second backend. It is not a controlled algorithm comparison, and we draw no cross-backend policy conclusion.

\section{Discussion and Threats to Validity}\label{sec:discussion}

\subsection{Discussion}

Across our evaluations, EnvScout discovers boundaries early under expensive execution and returns replayable OEBs.
EnvScout targets early discovery of many OEBs. By 300 executions, the comparators together found 191 distinct boundary signatures and EnvScout found 70. By 100 executions, the counts were 96 and 32 (Table~\ref{tab:rq1-provenance}). OG's AUC@300 was 35.3 versus EnvScout's 36.2 (Fig.~\ref{fig:rq2-rmst100}). Other policies can run alongside EnvScout when breadth outweighs early discovery.

In IaC practice, outcome and DF-OEBs complement coverage by giving developers or operators a pair to replay. The changed field, failing value, error signature, and classifier-assigned stage of the non-passing run indicate what to inspect, as our examples illustrate. Practitioners can then decide whether to patch, add a preflight check, or update compatibility documentation. We did not measure developer effort, diagnosis time, or how often OEBs lead to changes.

\subsection{Threats to Validity}\label{sec:threats}

\paragraph{Construct validity}
OEBs and adjacency are defined relative to schema granularity and the detector. The outcome rule uses the executor's completion report. It does not test service correctness or idempotence. Confirming a defect requires evidence beyond the observed pair. An OEB names only the changed field. Multi-field interactions appear as dependence on the surrounding configuration.
$\sigma$, $C_\sigma$, and $\mathcal{U}_\sigma$ have once-per-domain authoring costs ($C_\sigma$ is shared across 13 playbooks). Constraint errors or omitted fields can alter the feasible space and observed boundaries. Single-field changes ($\mathrm{dist}_\sigma=1$) may differ in operational impact.
We authored $\sigma$ (13 fields, 96 values and pool elements), $C_\sigma$ (29 rule entries across five tables for all policies and PICT), one outcome rule, and value-realizing data: base images, service/repository/runtime entries, and engine pins. The rules admit 108 of the 15,120 combinations of OS family, version, architecture, package manager, repository, engine, and Python version (Table~\ref{tab:schema}). For the subjects, we wrote 13 entry pins, 6 upstream fixes for errors blocking every environment, 4 \texttt{requirements.yml} files, dependency profiles for 9 playbooks (101 entries), and one preflight task per example.
We based the rules on the ansible-core support matrix and distribution release, package, and image pages. One Python version uses a third-party archive. The replication package includes all five rule tables.
Incorrect rules can hide boundaries by excluding feasible configurations or cause setup failures by admitting incompatible ones. Sharing the rules across policies does not validate them. The single changed field can bundle several raw values. Section~\ref{sec:diagnostic-case} gives the changed value for each example. We did not measure authoring effort or diagnostic utility across field granularities. RQ1 measured how consistently annotators and the classifier assigned failure stages. Agreement alone does not establish the true stage.

\paragraph{Internal validity}
Initial configurations, mutation operators, timeouts, and budget accounting are potential confounders in search comparisons. All methods share the executor, detector, and classifier. Scheduling also differs: SKOLL observes every prior outcome before proposing, whereas other policies propose with outcomes pending (up to five concurrent candidates initially for EnvScout, 25 workers otherwise). We did not measure this scheduling effect. Host-load build timeouts can persist (final-timeout rows form no OEB), and caches fill during experiments. Some distinct network settings produced the same connectivity (Table~\ref{tab:schema}). Nondeterminism arises from package repositories, container builds, networks, scheduling, and random streams. For the finite set of repetitions, we recorded run metadata, manifest/catalog hashes, component versions, and replay outputs. We reran only the first three OEBs detected per EnvScout run. A signature can recur across runs without a rerun.

\paragraph{External validity}
Our evaluation of configuration-management IaC covered 13 public Ansible playbooks (2--52 tasks) from five repositories across four owner groups on one container backend. The evaluation excluded cloud-provider state, privileged hosts, proprietary services, and multi-machine orchestration. Containers may differ from VMs or bare metal in kernel behavior, systemd lifecycle, and low-level network policy. While the Puppet check (Section~\ref{sec:evaluation}) shows the task can be instantiated for a second system, results should not be generalized to Terraform, Kubernetes, or cloud provisioning without new evidence.

\section{Related Work}\label{sec:relwork}

Prior IaC studies catalog program-like faults, deployment failures, misconfigurations, and state-reconciliation defects, while examining automated tests, idempotence, convergence, Puppet verification, and fault detection~\cite{drosos2024oopsla,hassan2024fse,sokolowski2024act,hummer2013testing,hanappi2016oopsla,shambaugh2016rehearsal,sotiropoulos2020icse}.
We treat the operational environment as the synthesized input, execute the IaC artifact in it under an outcome check, and return adjacent pairs with their origin record.

Beyond IaC, researchers analyze fault-triggering interactions~\cite{kuhn2004interaction}, build constrained suites~\cite{cohen2008constructing}, sample and prioritize configurations~\cite{qu2008issta}, and prioritize tests to detect misconfigurations~\cite{cheng2021issta}. Search-based techniques explore large spaces~\cite{harman2001search,mcminn2004search}, and fuzzers test IaC programs~\cite{coppa2025issta}.
Related methods include coverage generators such as PICT~\cite{pict}, prioritized combinatorial interaction testing~\cite{bryce2007test}, and base choice (varying one parameter at a time around a base)~\cite{ammann1994using}.
The closest language-based IaC tests vary mocked resource definitions~\cite{sokolowski2024act} or fuzz and concolically explore resource states~\cite{coppa2025issta}.
Among combinatorial work, covering-array fault characterization~\cite{yilmaz2006covering} and iGen~\cite{nguyen2016fse} are closest, yet they target coverage or interaction inference and may only incidentally execute adjacent configurations.
OEB testing seeks replayable E2E deployment evidence in synthesized operational environments as a feasible adjacent \textsc{Pass}/\textsc{Non-pass} pair differing in one schema field (RQ3).
Delta debugging minimizes a pass/fail contrast toward a failure-inducing difference~\cite{zeller1999esec,zeller2002tse}, whereas OEB testing searches under budget for schema-relative adjacent contrasts as replayable diagnostic evidence. Adjacency alone does not establish a minimal failure-inducing change.
RQ4's DTM comparator applies ddmin-style minimization against a fixed passing base under the same budget. DTM does not guarantee a 1-minimal result, and we did not run isolating delta debugging.\looseness=-1

Finally, compatibility testing and environment prioritization study software across platform, browser, device, or distributed quality-assurance (QA) environments~\cite{yoon2008issta,kwon2018icse,khalid2014fse,memon2004icse}. Systems and software-engineering work analyzes configuration dependencies, heterogeneous-unsafe parameters, and compatibility issues~\cite{chen2020fse,ma2021eurosys,huang2021ase}.
Skoll~\cite{memon2004icse} is the closest precursor, exploring a multi-dimensional QA space via feedback-driven adaptation whose nearest-neighbor strategy tests one-option neighbors of failing configurations.
Skoll assigns tests to existing client machines to characterize failures. RQ4 compares EnvScout with an adaptation of its nearest-neighbor strategy (Section~\ref{sec:rq4}).
OEB testing synthesizes environments from the schema, runs the same IaC artifact in them, and reports replayable OEBs.

\section{Conclusion}\label{sec:conclusion}
When the same IaC artifact's outcomes vary across environments, a failed execution alone does not identify which difference to investigate.
We formulate IaC environment testing as a budgeted search for Operational Environment Boundaries (executed pass/fail pairs differing in one environment field). In our container-based framework, EnvScout expands from passing configurations to their single-field neighbors.
On 13 public Ansible playbooks, EnvScout averaged fewer executions to the first OEB than each of the five search baselines and, separately, than adapted Skoll (one configuration at a time per run). In both comparisons, a run with no OEB in its first 100 executions contributed 100.
Offline, we found at most one adjacent pair in the first 300 cases of each unprioritized combinatorial suite.

We used selected boundaries to build preflight checks.
A Puppet check suggests the task can be instantiated for a second backend, while broader backend coverage and developer-triage impact \mbox{remain future work}.

\section*{Acknowledgments}
This work was supported by Institute of Information \& communications Technology Planning \& Evaluation(IITP) grant funded by the Korea government(MSIT) (No.2024-00406245, Development of Software-Defined Infrastructure Technologies for Future Mobility).
We used ChatGPT, Claude, and Gemini to correct grammar, refine tables and figures, and help implement parts of the algorithm.
\noindent\textbf{Data availability.}
The replication package will be made publicly available.

\bibliographystyle{IEEEtran}
\bibliography{references}

\begin{thebibliography}{10}
\providecommand{\url}[1]{#1}
\csname url@samestyle\endcsname
\providecommand{\newblock}{\relax}
\providecommand{\bibinfo}[2]{#2}
\providecommand{\BIBentrySTDinterwordspacing}{\spaceskip=0pt\relax}
\providecommand{\BIBentryALTinterwordstretchfactor}{4}
\providecommand{\BIBentryALTinterwordspacing}{\spaceskip=\fontdimen2\font plus
\BIBentryALTinterwordstretchfactor\fontdimen3\font minus
  \fontdimen4\font\relax}
\providecommand{\BIBforeignlanguage}[2]{{%
\expandafter\ifx\csname l@#1\endcsname\relax
\typeout{** WARNING: IEEEtran.bst: No hyphenation pattern has been}%
\typeout{** loaded for the language `#1'. Using the pattern for}%
\typeout{** the default language instead.}%
\else
\language=\csname l@#1\endcsname
\fi
#2}}
\providecommand{\BIBdecl}{\relax}
\BIBdecl

\bibitem{morris2016infrastructure}
K.~Morris, \emph{Infrastructure as code: managing servers in the cloud}.\hskip
  1em plus 0.5em minus 0.4em\relax O'Reilly Media, Inc., 2016.

\bibitem{guerriero2019adoption}
M.~Guerriero, M.~Garriga, D.~A. Tamburri, and F.~Palomba, ``Adoption, support,
  and challenges of infrastructure-as-code: Insights from industry,'' in
  \emph{2019 IEEE International conference on software maintenance and
  evolution (ICSME)}.\hskip 1em plus 0.5em minus 0.4em\relax IEEE, 2019, pp.
  580--589.

\bibitem{spinellis2012don}
D.~Spinellis, ``Don't install software by hand,'' \emph{IEEE software},
  vol.~29, no.~4, pp. 86--87, 2012.

\bibitem{hummer2013testing}
W.~Hummer, F.~Rosenberg, F.~Oliveira, and T.~Eilam, ``Testing idempotence for
  infrastructure as code,'' in \emph{ACM/IFIP/USENIX International Conference
  on Distributed Systems Platforms and Open Distributed Processing}.\hskip 1em
  plus 0.5em minus 0.4em\relax Springer, 2013, pp. 368--388.

\bibitem{sobhani2025works}
G.~Sobhani, I.~Haque, and T.~Sharma, ``It works (only) on my machine: A study
  on reproducibility smells in {Ansible} scripts,'' in \emph{2025 IEEE/ACM 22nd
  International Conference on Mining Software Repositories (MSR)}, 2025, pp.
  384--395.

\bibitem{carvalho2025mitigating}
M.~F. Carvalho~Naz\'{a}rio, R.~Bonif\'{a}cio, and G.~Pinto, ``Mitigating
  configuration differences between development and production environments: A
  catalog of strategies,'' in \emph{Proceedings of the 29th International
  Conference on Evaluation and Assessment in Software Engineering}, ser. EASE
  '25.\hskip 1em plus 0.5em minus 0.4em\relax New York, NY, USA: Association
  for Computing Machinery, 2025, pp. 316--326.

\bibitem{drosos2024oopsla}
G.-P. Drosos, T.~Sotiropoulos, G.~Alexopoulos, D.~Mitropoulos, and Z.~Su,
  ``When your infrastructure is a buggy program: Understanding faults in
  infrastructure as code ecosystems,'' \emph{Proc. ACM Program. Lang.}, vol.~8,
  no. OOPSLA2, pp. 2490--2520, Oct. 2024.

\bibitem{hassan2024fse}
M.~M. Hassan, J.~Salvador, S.~K.~K. Santu, and A.~Rahman, ``State
  reconciliation defects in infrastructure as code,'' \emph{Proc. ACM Softw.
  Eng.}, vol.~1, no. FSE, pp. 1865--1888, Jul. 2024.

\bibitem{sotiropoulos2020icse}
T.~Sotiropoulos, D.~Mitropoulos, and D.~Spinellis, ``Practical fault detection
  in {Puppet} programs,'' in \emph{Proceedings of the ACM/IEEE 42nd
  International Conference on Software Engineering}, 2020, pp. 26--37.

\bibitem{kwon2018icse}
J.-H. Kwon, I.-Y. Ko, and G.~Rothermel, ``Prioritizing browser environments for
  web application test execution,'' in \emph{Proceedings of the 40th
  International Conference on Software Engineering}, 2018, pp. 468--479.

\bibitem{khalid2014fse}
H.~Khalid, M.~Nagappan, E.~Shihab, and A.~E. Hassan, ``Prioritizing the devices
  to test your app on: A case study of {Android} game apps,'' in
  \emph{Proceedings of the 22nd ACM SIGSOFT International Symposium on
  Foundations of Software Engineering}, 2014, pp. 610--620.

\bibitem{memon2004icse}
A.~Memon, A.~Porter, C.~Yilmaz, A.~Nagarajan, D.~Schmidt, and B.~Natarajan,
  ``Skoll: distributed continuous quality assurance,'' in \emph{Proceedings.
  26th International Conference on Software Engineering}, 2004, pp. 459--468.

\bibitem{cohen2008constructing}
M.~B. Cohen, M.~B. Dwyer, and J.~Shi, ``Constructing interaction test suites
  for highly-configurable systems in the presence of constraints: A greedy
  approach,'' \emph{IEEE Transactions on Software Engineering}, vol.~34, no.~5,
  pp. 633--650, 2008.

\bibitem{shambaugh2016rehearsal}
R.~Shambaugh, A.~Weiss, and A.~Guha, ``Rehearsal: A configuration verification
  tool for {Puppet},'' in \emph{Proceedings of the 37th ACM SIGPLAN Conference
  on Programming Language Design and Implementation}, 2016, pp. 416--430.

\bibitem{hanappi2016oopsla}
O.~Hanappi, W.~Hummer, and S.~Dustdar, ``Asserting reliable convergence for
  configuration management scripts,'' in \emph{Proceedings of the 2016 ACM
  SIGPLAN international conference on object-oriented programming, systems,
  languages, and applications}, 2016, pp. 328--343.

\bibitem{bufalino2023kubesonde}
J.~Bufalino, M.~Di~Francesco, and T.~Aura, ``Analyzing microservice
  connectivity with {Kubesonde},'' in \emph{Proceedings of the 31st ACM Joint
  European Software Engineering Conference and Symposium on the Foundations of
  Software Engineering}, ser. ESEC/FSE 2023.\hskip 1em plus 0.5em minus
  0.4em\relax New York, NY, USA: Association for Computing Machinery, 2023, pp.
  2038--2043.

\bibitem{fogel2015batfish}
A.~Fogel, S.~Fung, L.~Pedrosa, M.~Walraed-Sullivan, R.~Govindan, R.~Mahajan,
  and T.~Millstein, ``A general approach to network configuration analysis,''
  in \emph{12th USENIX Symposium on Networked Systems Design and Implementation
  (NSDI 15)}, 2015, pp. 469--483.

\bibitem{kakarla2020selfstarter}
S.~K.~R. Kakarla, A.~Tang, R.~Beckett, K.~Jayaraman, T.~Millstein, Y.~Tamir,
  and G.~Varghese, ``Finding network misconfigurations by automatic template
  inference,'' in \emph{17th USENIX Symposium on Networked Systems Design and
  Implementation (NSDI 20)}, 2020, pp. 999--1013.

\bibitem{yilmaz2006covering}
C.~Yilmaz, M.~B. Cohen, and A.~A. Porter, ``Covering arrays for efficient fault
  characterization in complex configuration spaces,'' \emph{IEEE Transactions
  on Software Engineering}, vol.~32, no.~1, pp. 20--34, 2006.

\bibitem{nguyen2016fse}
T.~Nguyen, U.~Koc, J.~Cheng, J.~S. Foster, and A.~A. Porter, ``{iGen}: dynamic
  interaction inference for configurable software,'' in \emph{Proceedings of
  the 2016 24th ACM SIGSOFT International Symposium on Foundations of Software
  Engineering}, ser. FSE 2016.\hskip 1em plus 0.5em minus 0.4em\relax New York,
  NY, USA: Association for Computing Machinery, 2016, pp. 655--665.

\bibitem{zeller2002tse}
A.~Zeller and R.~Hildebrandt, ``Simplifying and isolating failure-inducing
  input,'' \emph{IEEE Transactions on Software Engineering}, vol.~28, no.~2,
  pp. 183--200, 2002.

\bibitem{pict}
\BIBentryALTinterwordspacing
Microsoft, ``{PICT: Pairwise Independent Combinatorial Tool},'' GitHub
  repository release v3.7.4, 2022, accessed June 28, 2026. [Online]. Available:
  \url{https://github.com/microsoft/pict/releases/tag/v3.7.4}
\BIBentrySTDinterwordspacing

\bibitem{bryce2007test}
R.~C. Bryce and A.~M. Memon, ``Test suite prioritization by interaction
  coverage,'' in \emph{Proceedings of the Workshop on Domain Specific
  Approaches to Software Test Automation (DoSTA)}, 2007, pp. 1--7.

\bibitem{sokolowski2024act}
D.~Sokolowski, D.~Spielmann, and G.~Salvaneschi, ``Automated infrastructure as
  code program testing,'' \emph{IEEE Transactions on Software Engineering},
  vol.~50, no.~6, pp. 1585--1599, 2024.

\bibitem{kuhn2004interaction}
D.~R. Kuhn, D.~R. Wallace, and A.~M. Gallo, ``Software fault interactions and
  implications for software testing,'' \emph{IEEE transactions on software
  engineering}, vol.~30, no.~6, pp. 418--421, 2004.

\bibitem{qu2008issta}
X.~Qu, M.~B. Cohen, and G.~Rothermel, ``Configuration-aware regression testing:
  an empirical study of sampling and prioritization,'' in \emph{Proceedings of
  the 2008 international symposium on Software testing and analysis}, 2008, pp.
  75--86.

\bibitem{cheng2021issta}
R.~Cheng, L.~Zhang, D.~Marinov, and T.~Xu, ``Test-case prioritization for
  configuration testing,'' in \emph{Proceedings of the 30th ACM SIGSOFT
  International Symposium on Software Testing and Analysis}, ser. ISSTA
  2021.\hskip 1em plus 0.5em minus 0.4em\relax New York, NY, USA: Association
  for Computing Machinery, 2021, pp. 452--465.

\bibitem{harman2001search}
M.~Harman and B.~F. Jones, ``Search-based software engineering,''
  \emph{Information and software Technology}, vol.~43, no.~14, pp. 833--839,
  2001.

\bibitem{mcminn2004search}
P.~McMinn, ``Search-based software test data generation: a survey,''
  \emph{Software testing, Verification and reliability}, vol.~14, no.~2, pp.
  105--156, 2004.

\bibitem{coppa2025issta}
E.~Coppa, D.~Sokolowski, and G.~Salvaneschi, ``Hybrid fuzzing of infrastructure
  as code programs (short paper),'' in \emph{Proceedings of the 34th ACM
  SIGSOFT International Symposium on Software Testing and Analysis}, ser. ISSTA
  Companion '25.\hskip 1em plus 0.5em minus 0.4em\relax New York, NY, USA:
  Association for Computing Machinery, 2025, pp. 92--97.

\bibitem{ammann1994using}
P.~Ammann and J.~Offutt, ``Using formal methods to derive test frames in
  category-partition testing,'' in \emph{Proceedings of the Ninth Annual
  Conference on Computer Assurance (COMPASS)}, 1994, pp. 69--79.

\bibitem{zeller1999esec}
A.~Zeller, ``Yesterday, my program worked. {Today}, it does not. {Why}?'' in
  \emph{Proceedings of the 7th European Software Engineering Conference Held
  Jointly with the 7th ACM SIGSOFT International Symposium on Foundations of
  Software Engineering (ESEC/FSE)}.\hskip 1em plus 0.5em minus 0.4em\relax
  Springer, 1999, pp. 253--267.

\bibitem{yoon2008issta}
I.-C. Yoon, A.~Sussman, A.~Memon, and A.~Porter, ``Effective and scalable
  software compatibility testing,'' in \emph{Proceedings of the 2008
  International Symposium on Software Testing and Analysis}, ser. ISSTA
  '08.\hskip 1em plus 0.5em minus 0.4em\relax New York, NY, USA: Association
  for Computing Machinery, 2008, pp. 63--74.

\bibitem{chen2020fse}
Q.~Chen, T.~Wang, O.~Legunsen, S.~Li, and T.~Xu, ``Understanding and
  discovering software configuration dependencies in cloud and datacenter
  systems,'' in \emph{Proceedings of the 28th ACM Joint Meeting on European
  Software Engineering Conference and Symposium on the Foundations of Software
  Engineering}, 2020, pp. 362--374.

\bibitem{ma2021eurosys}
S.~Ma, F.~Zhou, M.~D. Bond, and Y.~Wang, ``Finding heterogeneous-unsafe
  configuration parameters in cloud systems,'' in \emph{Proceedings of the
  Sixteenth European Conference on Computer Systems}, 2021, pp. 410--425.

\bibitem{huang2021ase}
H.~Huang, M.~Wen, L.~Wei, Y.~Liu, and S.-C. Cheung, ``Characterizing and
  detecting configuration compatibility issues in {Android} apps,'' in
  \emph{2021 36th IEEE/ACM International Conference on Automated Software
  Engineering (ASE)}.\hskip 1em plus 0.5em minus 0.4em\relax IEEE, 2021, pp.
  517--528.

\end{thebibliography}

\end{document}